\documentclass{iopjournal}

\usepackage{ragged2e}
\begin{document}
\justifying
\articletype{Addendum} %	 e.g. Paper, Letter, Topical Review...

\title{Addendum: Theory of tunnel magnetoresistance in magnetic tunnel junctions with hexagonal boron nitride barriers: mechanism and application to ferromagnetic alloy electrodes (2025 \textit{J. Phys. D: Appl. Phys.} 58 465302)
}

\author{I Kurniawan$^{1,*}$, Y Miura$^{1,2}$, and K Masuda$^{1,*}$}

\affil{$^1$ Research Center for Magnetic and Spintronic Materials, National Institute for Materials Science (NIMS), Tsukuba 305-0047, Japan}

\affil{$^2$ Faculty of Electrical Engineering and Electronics, Kyoto Institute of Technology, Matsugasaki, Sakyo-ku, Kyoto, 606-8585, Japan}

%\ead{kurniawan.ivan@nims.go.jp}
\affil{$^*$Author to whom any correspondence should be addressed.}

%\affil{$^1$Department, Institution, City, Country}

%\affil{$^2$Department, Institution, City, Country}

\email{kurniawan.ivan@nims.go.jp; masuda.keisuke@nims.go.jp}

\keywords{first-principles calculation, tunneling magnetoresistance, magnetic tunnel junction,
hexagonal boron nitride, surface state, two-dimensional materials}

\begin{abstract}
\justifying
In a recent publication (Kurniawan I \textit{et al} 2025 \textit{J. Phys. D: Appl.
Phys.} \textbf{58} 465302), we proposed that the large tunneling magnetoresistance (TMR)
of hcp-Co/\textit{h}-BN/hcp-Co(0001) junctions originates from resonant tunneling
of surface states of the Co electrodes, distinct from bulk coherent tunneling and
interfacial resonant tunneling. Here we provide a simple picture of this mechanism. By
decoupling the \textit{h}-BN barrier from the electrodes and finally replacing it by
vacuum, we show that the minority-spin transmission ring near $\Gamma$ persists without
the barrier and is therefore determined by the surface of the electrodes. The symmetry- and
layer-resolved $\mathbf{k}_\parallel$-resolved projected density of states identifies
this ring as originating from a surface state of Co(0001) with $s$, $p_z$, and $d_{z^2}$
character. In Co/vacuum/Co junctions, the
TMR ratio saturates once the Co--Co separation exceeds about 10~\AA.
\end{abstract}

\section{Introduction}

\begin{figure}
    \includegraphics[width=0.5\textwidth]{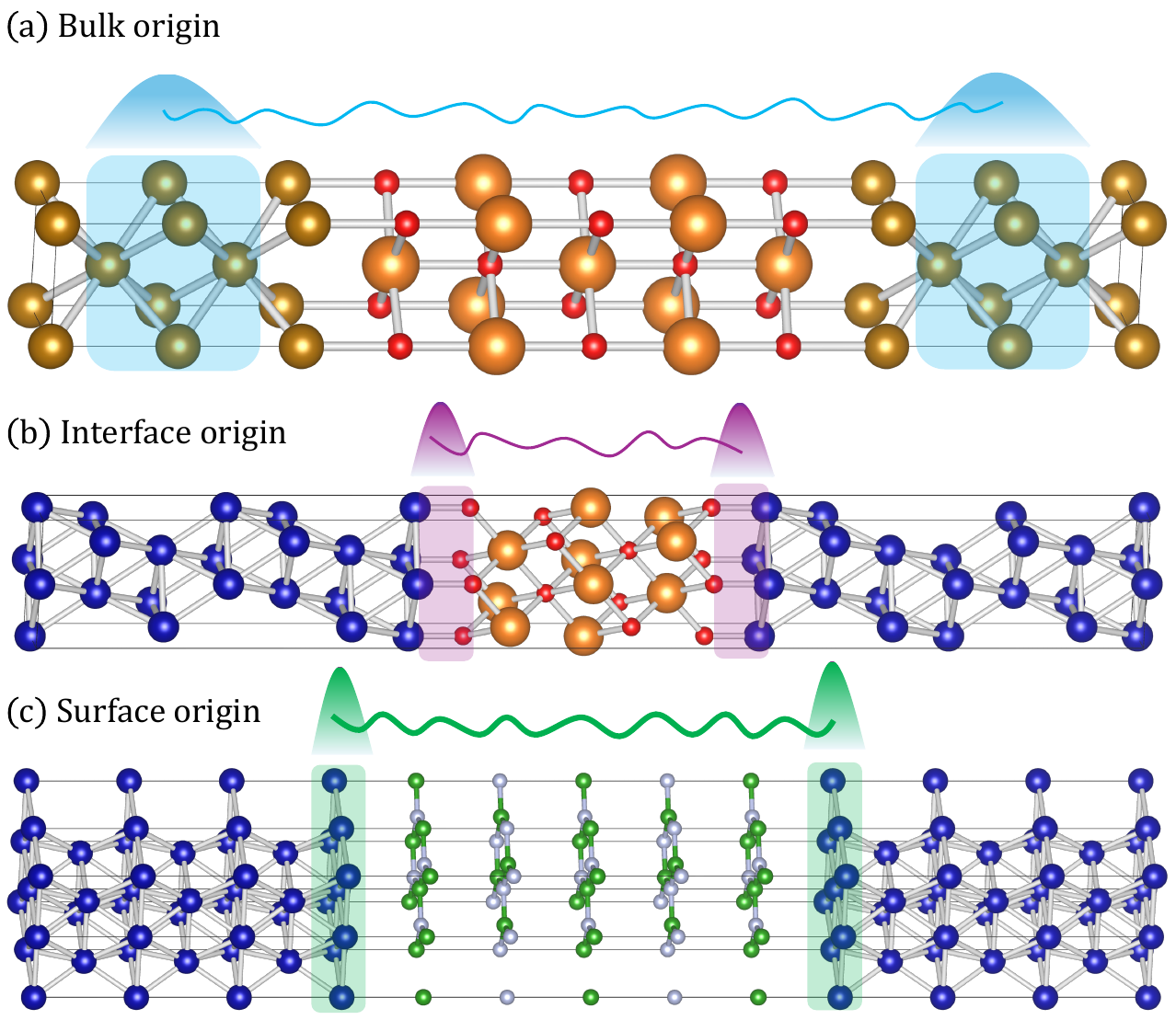}
  \caption{Three mechanisms of large TMR. (a) Bulk coherent tunneling in
  Fe/MgO(001)/Fe~\cite{butler2001,mathon2001}. (b) Interfacial resonant tunneling in
  Co/MgO(111)/Co~\cite{masuda2020}. (c) Surface-state resonant tunneling in
  Co/\textit{h}-BN(0001)/Co~\cite{kurniawan2025}.}
  % NOTE: reorder references at the end
  \label{fig1}
\end{figure}

In this addendum, we provide a simple picture of the surface-state resonant tunneling
introduced in our earlier article~\cite{kurniawan2025}. Large tunneling
magnetoresistance (TMR) has been explained by bulk coherent tunneling, as in
Fe/MgO(001)/Fe~\cite{butler2001,mathon2001} [Fig.~\ref{fig1}(a)], and has been proposed
to arise from resonant tunneling through interface states formed by electrode--barrier
hybridization, as in Co/MgO(111)/Co~\cite{masuda2020,masuda2021} [Fig.~\ref{fig1}(b)].
In Ref.~\cite{kurniawan2025}, we proposed a third mechanism for
hcp-Co/\textit{h}-BN/hcp-Co(0001) junctions, in which the \textit{h}-BN barrier binds
weakly to the electrodes through van der Waals interactions and spin-polarized surface
states of Co survive at the interface [Fig.~\ref{fig1}(c)]. There, the large TMR was
attributed to resonant tunneling between Co surface states, based mainly on the energy
dependence of the transmittance and the density of states.

Here we examine this mechanism with two complementary approaches. First, we decouple
the \textit{h}-BN barrier from the electrodes and finally replace it by vacuum, to test
whether the resonance is determined by the electrodes rather than by the barrier
material. We find that the minority-spin transmission ring near $\Gamma$ survives
without the barrier. Second, we analyze the $\mathbf{k}_\parallel$-resolved projected
density of states (PDOS) of the electrode layers, similarly to the analysis that revealed
interfacial resonant tunneling in Co/MgO(111)/Co~\cite{masuda2020,masuda2021}, and identify the
state carrying the ring as a surface state of Co(0001) with $s$, $p_z$, and $d_{z^2}$
character.

\section{Computational details}
The computational details follow Ref.~\cite{kurniawan2025}: hcp-Co/\textit{h}-BN/hcp-Co(0001)
junctions with a five-monolayer \textit{h}-BN barrier in the B-top configuration, an
in-plane lattice constant of 2.5~\AA, and a physisorption distance $d = 3.25$~\AA\
between Co and \textit{h}-BN, with the transmission calculated using the
{\scriptsize PWCOND} code~\cite{choi1999,smogunov2004} of {\scriptsize QUANTUM
ESPRESSO}~\cite{giannozzi2017}. To decouple the barrier from the electrodes, we
construct unrelaxed model junctions in which we (i) increase $d$ symmetrically up to
7.25~\AA\ while keeping the \textit{h}-BN stack (13.32~\AA) fixed, and (ii) remove
\textit{h}-BN, giving hcp-Co/vacuum/hcp-Co with either the same Co--Co separation as at
$d = 3.25$~\AA\ (19.82~\AA) or Co--Co separations from 4 to 30~\AA, measured between the
surface Co planes.

The spin-resolved transmittance $T^{\sigma}(\mathbf{k}_\parallel)$ at the Fermi energy
is evaluated on a $100\times100$ $\mathbf{k}_\parallel$ mesh and averaged over the
two-dimensional Brillouin zone, where $\sigma$ labels the spin in the left electrode.
For the vacuum junctions we use the pessimistic TMR ratio
$(T_\mathrm{P}-T_\mathrm{AP})/T_\mathrm{P}$, with $T_\mathrm{P}$ and $T_\mathrm{AP}$ summed over both
spins in the parallel (P) and antiparallel (AP) configurations. The
$\mathbf{k}_\parallel$-resolved projected density of states (PDOS) is obtained from a
non-self-consistent calculation for the periodic supercell of the scattering region on
the same $\mathbf{k}_\parallel$ mesh, with Methfessel--Paxton smearing of 0.01~Ry. The
supercell contains seven Co layers on each side of the barrier [Fig.~\ref{fig1}(c)],
labeled Co7 (surface) to Co1, which lies near the center of the resulting periodic
14-layer Co slab. We use the sum of the $s$, $p_z$, and $d_{z^2}$ components, which form the
$\Delta_1$ representation at $\Gamma$, and refer to it as the $s+p_z+d_{z^2}$ PDOS.

\section{Results and Discussion}
\begin{figure*}
  \centering
\includegraphics[width=\textwidth]{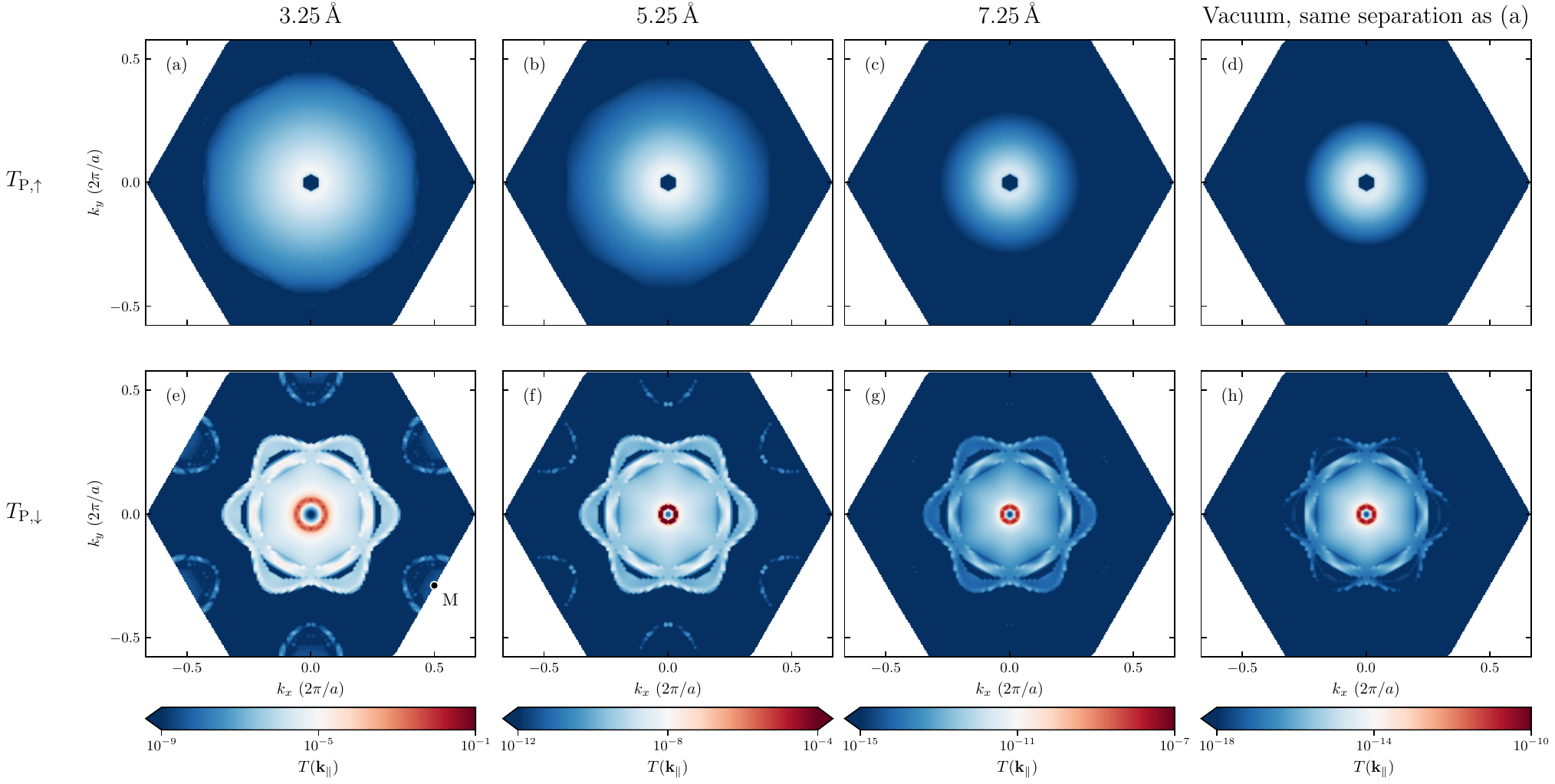}
  \caption{$\mathbf{k}_\parallel$-resolved transmittance at the Fermi energy in the
  parallel magnetic configuration for (a)--(d) majority-spin ($T_{\mathrm{P},\uparrow}$)
  and (e)--(h) minority-spin ($T_{\mathrm{P},\downarrow}$) electrons. In the
  hcp-Co/\textit{h}-BN/hcp-Co(0001) junctions, the five-monolayer \textit{h}-BN barrier
  is kept at a fixed thickness of 13.32~\AA, while the Co--\textit{h}-BN interfacial
  distance $d$ on both sides is increased from the physisorption distance of 3.25~\AA\
  [(a), (e); Ref.~\cite{kurniawan2025}] to 5.25~\AA\ [(b), (f)] and 7.25~\AA\
  [(c), (g)]. Panels (d) and (h) show the hcp-Co/vacuum/hcp-Co junction with
  \textit{h}-BN removed, keeping the Co--Co separation (19.82~\AA) equal to that in
  (a) and (e). Each column uses its own logarithmic color scale. 
  Panels (a) and (e) are adapted from Ref.~\cite{kurniawan2025}.
  \copyright~IOP Publishing. Reproduced with permission. All rights reserved.}
  \label{fig2}
\end{figure*}

To test whether surface-state resonant tunneling depends on the barrier material, we
decouple the \textit{h}-BN barrier from the Co electrodes by increasing the interfacial
distance $d$ while keeping the \textit{h}-BN stack fixed (Fig.~\ref{fig2}). At the
physisorption distance $d = 3.25$~\AA, stabilized by the weak van der Waals
interaction, $T_{\mathrm{P},\downarrow}$ shows a pronounced, somewhat broadened ring
near $\Gamma$, which is absent in $T_{\mathrm{P},\uparrow}$ [Figs.~\ref{fig2}(a) and
\ref{fig2}(e)]; this ring was identified previously as the origin of the high TMR
ratio of this junction~\cite{kurniawan2025}. In all cases the transmittance vanishes at
$\Gamma$, because hcp Co has no $s+p_z+d_{z^2}$ band at the Fermi level for either
spin~\cite{kurniawan2025}.

When $d$ is increased to 5.25~\AA, the minority-spin ring contracts toward $\Gamma$ and
becomes sharper, while the features around the M points weaken [Fig.~\ref{fig2}(f)];
$T_{\mathrm{P},\uparrow}$ likewise becomes more concentrated around $\Gamma$
[Fig.~\ref{fig2}(b)]. At $d = 7.25$~\AA, $T_{\mathrm{P},\uparrow}$ is strongly
concentrated near $\Gamma$ [Fig.~\ref{fig2}(c)], and the minority-spin ring lies close
to $\Gamma$ [Fig.~\ref{fig2}(g)]. Both are already qualitatively similar to the
hcp-Co/vacuum/hcp-Co junction obtained by removing the \textit{h}-BN layers at the same
Co--Co separation of 19.82~\AA\ [Figs.~\ref{fig2}(d) and \ref{fig2}(h)]. The color
scales show that the overall transmittance decreases by several orders of magnitude
from the \textit{h}-BN to the vacuum junction, whereas the
$\mathbf{k}_\parallel$-resolved pattern remains essentially unchanged. The
\textit{h}-BN barrier therefore sets the magnitude of the transmittance, but not the
$\mathbf{k}_\parallel$ location of the resonance, which is determined by the surface states of the ferromagnetic Co electrodes.

To identify the state responsible for the minority-spin transmission ring, we analyze
the $\mathbf{k}_\parallel$-resolved PDOS of the Co layers. For interfacial resonant
tunneling in Co/MgO(111), the $\mathbf{k}_\parallel$-resolved DOS of the interfacial
atoms closely follows the $\mathbf{k}_\parallel$-resolved transmittance~\cite{masuda2020,masuda2021}. Here, the total PDOS near
$\Gamma$ also contains orbitals that couple only weakly to the slowly decaying
evanescent states in the barrier. We therefore project the PDOS onto the $s$, $p_z$,
and $d_{z^2}$ orbitals, which provide the slowest-decaying tunneling channel, as in
Fe/MgO(001)~\cite{butler2001} and as confirmed by our calculation of the complex band
structure of \textit{h}-BN~\cite{kurniawan2025}. This choice is consistent with the
vanishing transmittance at $\Gamma$, where no $s+p_z+d_{z^2}$ band of hcp Co crosses the
Fermi level~\cite{kurniawan2025}. Because the PDOS is obtained for a finite Co slab, we
use it to identify the character and spatial localization of the states, while
quantitative conclusions are based on the transmittance.

\begin{figure*}
  \centering
\includegraphics[width=\textwidth]{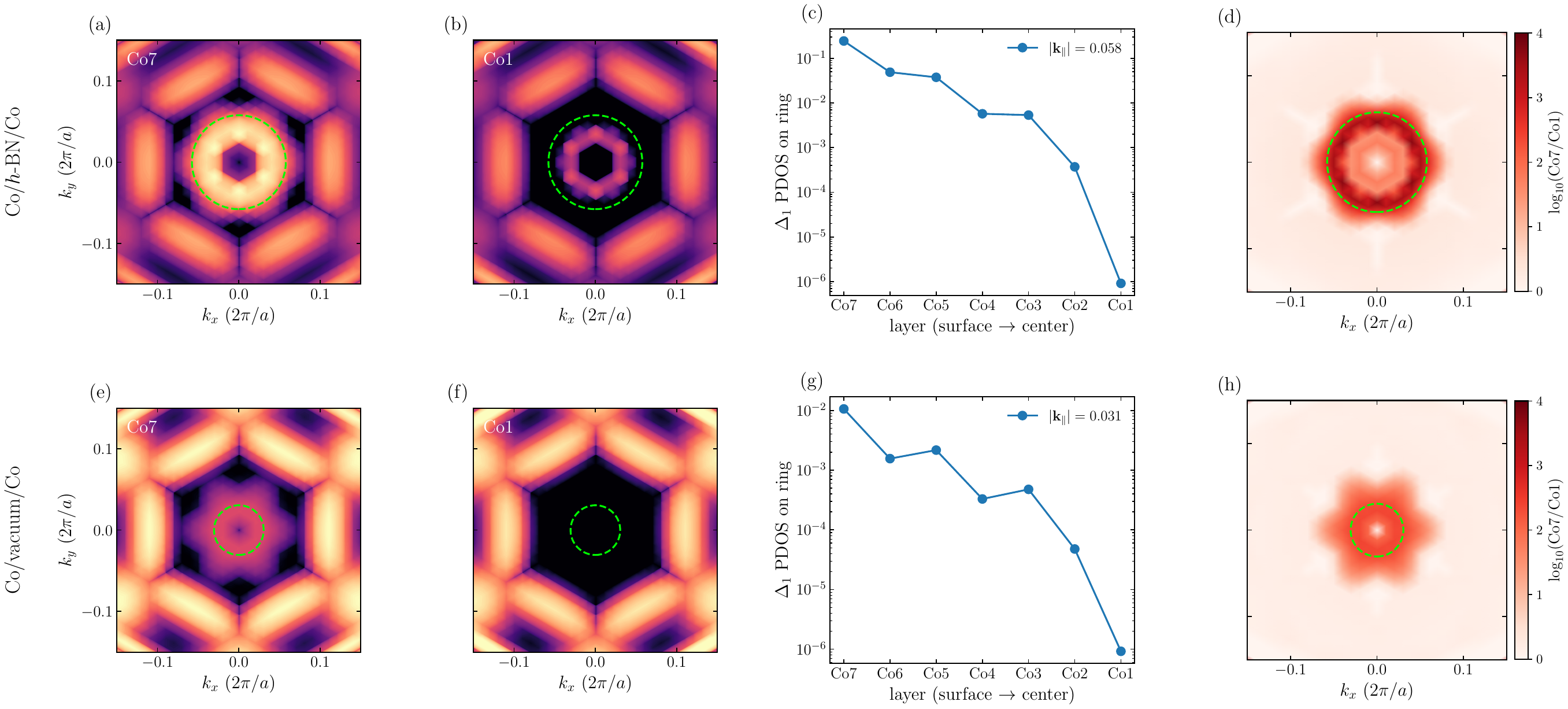}
    \caption{Identification of the minority-spin state responsible for the
transmission ring near $\Gamma$ in (a)--(d) hcp-Co/\textit{h}-BN/hcp-Co(0001) with
$d = 3.25$~\AA\ and (e)--(h) hcp-Co/vacuum/hcp-Co(0001). All quantities are
evaluated at the Fermi energy. (a), (b), (e), (f) $\mathbf{k}_\parallel$-resolved
$s+p_z+d_{z^2}$ minority-spin PDOS of the surface Co
layer (Co7) and the central Co layer of the slab (Co1), on a common logarithmic
color scale for each junction. The dashed green circle marks the radius at which
the angle-averaged $T_{\mathrm{P},\downarrow}(\mathbf{k}_\parallel)$ peaks appear
($|\mathbf{k}_\parallel| = 0.058$ and $0.031$ in units of $2\pi/a$ for the
\textit{h}-BN and vacuum junctions, respectively). (c), (g) Layer-resolved
$s+p_z+d_{z^2}$ PDOS on this ring, from the surface (Co7) to the center of the Co slab
(Co1). (d), (h) Surface localization of the $s+p_z+d_{z^2}$ PDOS,
$\log_{10}(\mathrm{PDOS}_{\mathrm{Co7}}/\mathrm{PDOS}_{\mathrm{Co1}})$, with the
same green circle.}
  \label{fig3}
\end{figure*}

Figures~\ref{fig3}(a) and \ref{fig3}(b) compare the minority-spin $s+p_z+d_{z^2}$ PDOS
of the surface layer (Co7) and the central layer of the slab (Co1) for
Co/\textit{h}-BN/Co. On the ring of maximum transmittance (green circle), the
$s+p_z+d_{z^2}$ weight is large in Co7 but strongly suppressed in Co1. The
layer-resolved PDOS on this ring [Fig.~\ref{fig3}(c)] decreases monotonically from the
surface by about five orders of magnitude, identifying a surface-localized state. The
surface-localization map in Fig.~\ref{fig3}(d), the ratio of the $s+p_z+d_{z^2}$ PDOS
of Co7 to that of Co1, shows that the transmission ring lies within the region where
this weight is localized at the surface, at its outer rim; at larger $\mathbf{k}_\parallel$,
where Co7 and Co1 carry comparable weight, the transmittance is negligible. The
Co/vacuum/Co junction shows the same features [Figs.~\ref{fig3}(e)--\ref{fig3}(h)]: an
$s+p_z+d_{z^2}$ ring confined to the surface layer, a monotonic decay toward the slab
center by about four orders of magnitude, and a transmission ring well inside the
surface-localized region. The weak even--odd modulation in Figs.~\ref{fig3}(c) and
\ref{fig3}(g) reflects the inequivalent A and B layers of the hcp stacking. These
results show that, once symmetry projection and layer resolution are included, the
$\mathbf{k}_\parallel$-resolved PDOS identifies the surface state responsible for
resonant tunneling, complementing the scattering-state analysis of
Ref.~\cite{kurniawan2025}. A simple DOS-based analysis can thus reveal resonant
tunneling, whether it originates from interfacial hybridization or from surface states.

\begin{figure*}
  \centering
\includegraphics[width=\textwidth]{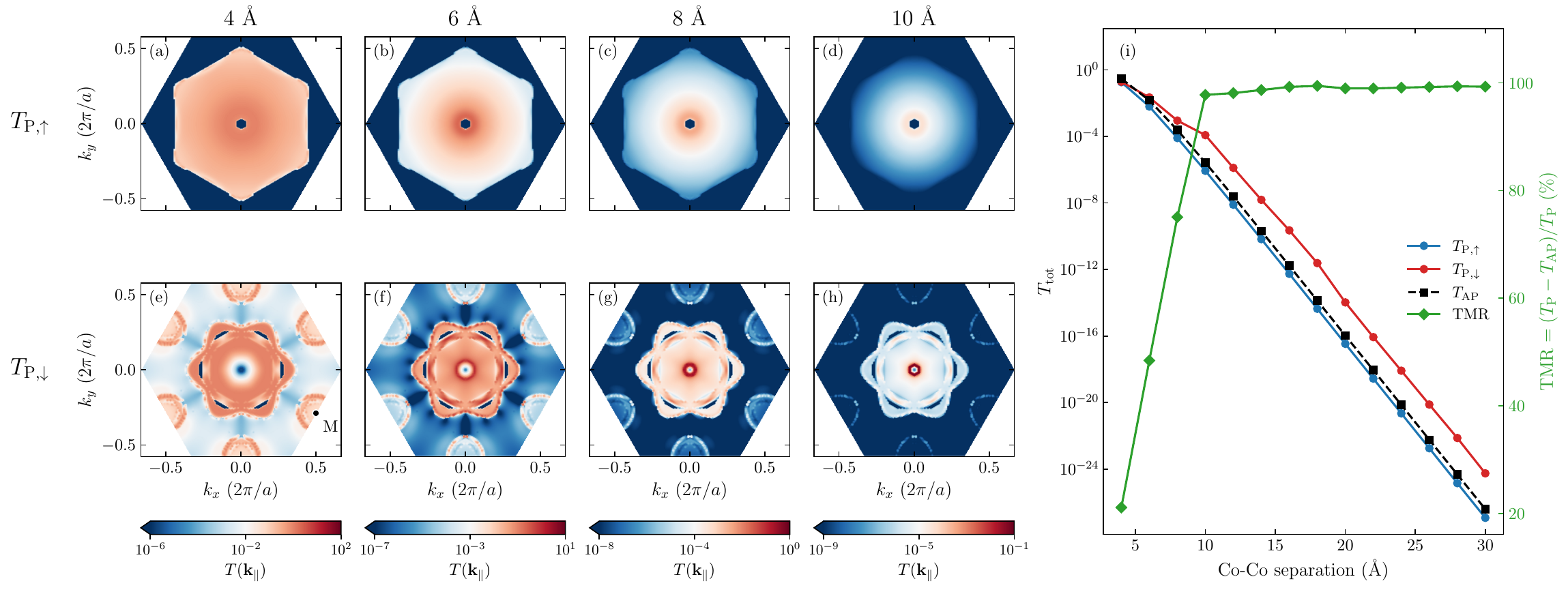}
    \caption{Dependence on the Co--Co separation in hcp-Co/vacuum/hcp-Co(0001) junctions.
(a)--(d) Majority-spin ($T_{\mathrm{P},\uparrow}$) and (e)--(h) minority-spin
($T_{\mathrm{P},\downarrow}$) $\mathbf{k}_\parallel$-resolved transmittance at the
Fermi energy in the parallel configuration for Co--Co separations of 4, 6, 8, and
10~\AA, measured between the surface Co planes. Each column uses a common logarithmic
color scale for both spins. (i) Integrated transmittance $T_{\mathrm{P},\uparrow}$,
$T_{\mathrm{P},\downarrow}$, and $T_{\mathrm{AP}}$ (left axis) and pessimistic TMR
ratio $(T_{\mathrm{P}}-T_{\mathrm{AP}})/T_{\mathrm{P}}$ (right axis) as a function
of the Co--Co separation. The separation of 19.82~\AA\ corresponds to the vacuum
junction in Figs.~\ref{fig2} and \ref{fig3}.}
  \label{fig4}
\end{figure*}

Finally, we examine hcp-Co/vacuum/hcp-Co junctions as a function of the Co--Co
separation, from 4 to 30~\AA; for reference, the interlayer spacing of hcp Co along
[0001] is about 2~\AA. Figure~\ref{fig4} shows the $\mathbf{k}_\parallel$-resolved
transmittance for separations of 4--10~\AA\ [Figs.~\ref{fig4}(a)-(h)] and the integrated transmittance and
pessimistic TMR ratio for all separations [Fig.~\ref{fig4}(i)]. At 4~\AA, the electrodes are strongly
coupled, close to contact. $T_{\mathrm{P},\uparrow}$ becomes progressively concentrated
around $\Gamma$ with increasing separation but never forms a ring
[Figs.~\ref{fig4}(a)--\ref{fig4}(d)]. In contrast, $T_{\mathrm{P},\downarrow}$ changes
qualitatively. At 4~\AA, it is dominated by six-lobed features away from $\Gamma$,
which is attributed to bulk-derived states, and by features around the M points
[Fig.~\ref{fig4}(e)]. At 6~\AA, the six-lobed features remain prominent and a
high-transmittance ring appears near $\Gamma$ [Fig.~\ref{fig4}(f)]. At 8~\AA, the ring
contracts toward $\Gamma$ [Fig.~\ref{fig4}(g)], and from 10~\AA\ onward it dominates
the minority-spin transmittance with little further change [Fig.~\ref{fig4}(h)].

Correspondingly, from 10~\AA\ the integrated $T_{\mathrm{P},\downarrow}$ exceeds
$T_{\mathrm{P},\uparrow}$ and $T_{\mathrm{AP}}$ by one to two orders of magnitude, and
the pessimistic TMR ratio saturates at about 98--99\% [Fig.~\ref{fig4}(i)]. All
channels decay exponentially with the separation, but their ratio changes only weakly,
showing that once the non-resonant channels are filtered out, the separation mainly
scales the magnitude of the surface-state resonant transmission. A dominant
contribution of surface states to tunneling across vacuum has also been reported for
Fe/vacuum/Fe~\cite{xu2006}. The separation of 20~\AA\ corresponds to the vacuum
junction in Figs.~\ref{fig2} and \ref{fig3}. At the largest separations, the resonance
becomes narrower than the $\mathbf{k}_\parallel$ mesh, so the integrated values there
carry some sampling uncertainty.

Taken together, Figs.~\ref{fig2}--\ref{fig4} distinguish surface-state resonant
tunneling from the two established mechanisms [Fig.~\ref{fig1}]. Unlike bulk coherent
tunneling, it does not rely on an $s+p_z+d_{z^2}$ band of the bulk electrode at $\Gamma$,
which is absent in hcp Co. Unlike interfacial resonant tunneling, in which the
resonant state is created by hybridization between the electrode and the
barrier~\cite{masuda2020,masuda2021}, the resonant state here is an intrinsic surface state of
Co(0001): it survives when the barrier is decoupled or removed, and its weight decays
from the free surface into the electrode. These
conclusions are based on ballistic transport through ideal interfaces and on unrelaxed
model geometries.

\ack{This research was partially supported by Grants-in-Aid for Scientific Research (Grant No. JP22H04966, JP23K03933, JP25H00743, and JP26K00993) from the Japan Society for the Promotion of Science. The calculations were performed on the Numerical Materials Simulator at NIMS.}
%ack{Sample text inserted for demonstration.}

%\funding{Sample text inserted for demonstration.}
% This section is a list of funder names and grant numbers

%\roles{Sample text inserted for demonstration.}
% List author names and the contributions made to the article, using terms from the NISO Contributor Roles Taxonomy (CRediT) https://credit.niso.org

%\data{Sample text inserted for demonstration.}
% For more information on IOP Publishing's research data policy see: https://publishingsupport.iopscience.iop.org/questions/research-data/

%\suppdata{Sample text inserted for demonstration.}

%\section*{References}

\end{document}